\documentclass{ws-ijmpa}
\usepackage{color}
\usepackage{graphicx}
\usepackage{booktabs}
\usepackage{cleveref}
\usepackage{url}
\crefname{section}{Sec.}{Sec.}
\Crefname{section}{Section}{Sections}
\crefname{figure}{Fig.}{Figs.}
\Crefname{figure}{Figure}{Figures}
\graphicspath{{fig/}}

\newcommand{\rtag}[2][]{\cite{#1}}
\newcommand{\reftag}[2][]{\rtag[#1]{#2}}
\newcommand{\reftagstar}[2][]{\rtag[#1]{#2}}
\newcommand{\reftagprel}[2][]{\rtag[#1]{#2}}
\newcommand{\reftagthry}[2][]{\rtag[#1]{#2}}

\begin{document}
\markboth{Y. Huang (for the STAR Collaboration)}
{An Overview of Recent Fluctuation Studies at STAR}

\catchline{}{}{}{}{}

\title{An Overview of Recent Fluctuation Studies at STAR}

\author{Yige Huang (for the STAR Collaboration)}

\address{State Key Laboratory of Heavy Ion Science and Technology, Institute of Modern Physics, Chinese Academy of Sciences, Lanzhou 730000, China}

\maketitle

\begin{abstract}

Event-by-event fluctuations in heavy-ion collisions are a useful experimental probe
of the properties of strongly interacting matter under extreme conditions.
The RHIC Beam Energy Scan program at STAR covers a wide range of baryon chemical potential,
from about 20~MeV to about 750~MeV, in collider and fixed-target configurations,
and has been completed with the final Run-25 data.
The studies presented in these proceedings include the cumulants of the (net-)proton number distribution measured in collider mode and fixed-target Au+Au collisions,
their dependence on the rapidity window and on the collision energy,
a finite-size scaling analysis of the cumulants,
and the higher-order factorial cumulants of the proton number distribution.
We also discuss relative particle yield fluctuations,
mean transverse momentum fluctuations,
the baryon--strangeness correlation,
and a measurement of the speed of sound from ultra-central collisions.

\keywords{QCD phase diagram; critical point; fluctuations; heavy-ion collisions; Beam Energy Scan}

\end{abstract}

\ccode{}

\section{Introduction}

\subsection{Fluctuations in Heavy-ion Collisions}

Quantum chromodynamics (QCD) is the fundamental theory of strongly interacting matter.
According to QCD, quarks and gluons are naturally confined in color-neutral hadrons.
Relativistic heavy-ion collisions create extreme conditions that deconfine quarks and gluons,
producing a new form of matter, the quark--gluon plasma (QGP).
Such a state of matter is believed to have existed in the early universe,
shortly after the Big Bang.
Studying this transition is therefore important for understanding the properties of QCD and the conditions of the early universe.

The resulting phase structure is commonly represented in the QCD phase diagram,
with the temperature $T$ and the baryon chemical potential $\mu_B$ on the two axes
\reftag[Luo:2020pef]{QCD phase diagram}.
First-principles lattice QCD calculations show that the transition between the hadronic phase and the QGP at vanishing $\mu_B$ is a smooth crossover
\reftag[Aoki:2006we]{lattice crossover T\_c}.
At large $\mu_B$, on the other hand,
various effective models predict the possible existence of a first-order phase transition,
which would be separated from the crossover region by a critical end point (CEP) \reftag[Rajagopal:2000wf,Bzdak:2019pkr]{QCD phase diagram review}.
The experimental confirmation of this structure is one of the central goals of heavy-ion collision experiments.

\begin{figure}[t]
\centering
\includegraphics[width=0.7\linewidth]{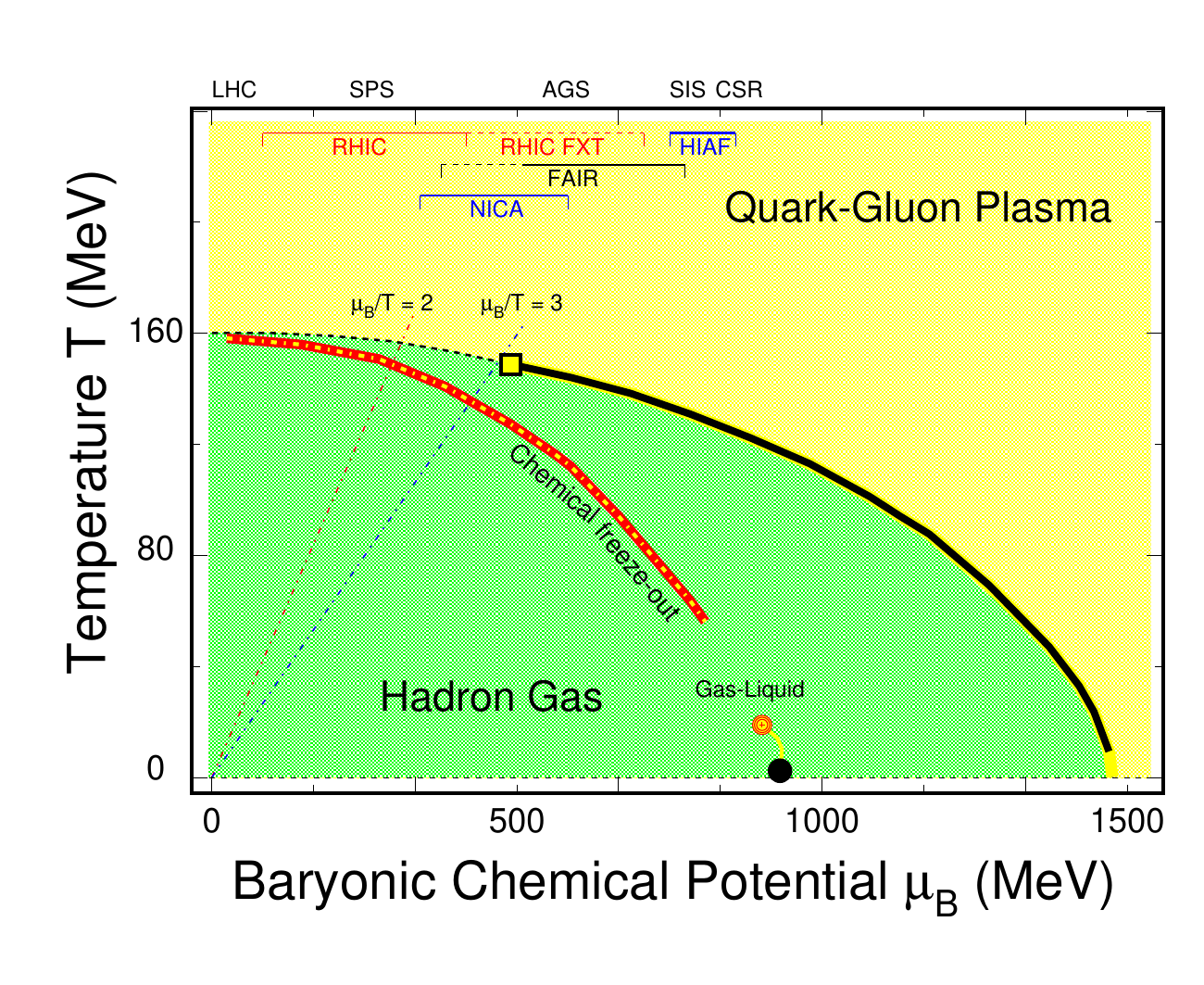}
\caption{
A schematic of the QCD phase diagram in the $(T,\mu_B)$ plane
\reftag[Luo:2020pef]{QCD phase diagram}.
}
\label{fig:phasediagram}
\end{figure}

Experimental measurements are carried out along the chemical freeze-out curve of the QCD phase diagram \reftag[Andronic:2017pug]{chemical freeze-out parameterization}, shown in \Cref{fig:phasediagram}.
The Beam Energy Scan (BES) therefore provides a systematic scan of the phase diagram.
Fluctuations of conserved charge numbers are a particularly powerful probe of this physics.
The key observation is that the correlation length $\xi$ of the medium diverges in the vicinity of a critical point,
and that the cumulants of the event-by-event multiplicity distribution of a conserved charge are sensitive to $\xi$,
for instance $C_2\sim\xi^2$ and $C_4\sim\xi^7$ \reftag[Stephanov:2011pb]{Stephanov critical fluctuations}.
Higher-order cumulants are expected to develop a non-monotonic dependence on the collision energy in the critical region.
In addition, fluctuations are also used to study other properties of strongly interacting matter,
such as the relevant degrees of freedom and the equation of state.

\subsection{The STAR Experiment and Beam Energy Scan Program}
\label{sec:bes}

The Solenoidal Tracker at RHIC (STAR) collected a large amount of experimental data from 2000 to 2026.
The Beam Energy Scan program of STAR was carried out in three stages: BES-I (2010--2017) covered the collider energies $\sqrt{s_{NN}}=7.7$--$200$~GeV,
BES-II (2018--2021) provided collider data between $\sqrt{s_{NN}}=7.7$ and $27$~GeV with a finer scan and extended the reach in the fixed-target (FXT) configuration down to $\sqrt{s_{NN}}=3$~GeV \reftag[STAR:2014bes2wp]{BES-II whitepaper},
and Run-25 (2025--2026) added fixed-target data at $\sqrt{s_{NN}}=4.2$, $4.5$ and $5.2$~GeV.
Taken together, the program gives the widest $\mu_B$ coverage achieved at a collider facility to date,
from about 20~MeV to about 750~MeV, and forms a high-precision scan of the QCD phase diagram.

Three detector upgrades were essential for the low-energy part of the program.
The inner Time Projection Chamber (iTPC) improves the $\mathrm{d}E/\mathrm{d}x$ resolution,
extends the acceptance and lowers the transverse momentum threshold for tracking \reftag[STAR:2015itpc]{iTPC design report}; the endcap Time-of-Flight (eTOF) extends particle identification to forward rapidity \reftag[STAR:2016etof]{eTOF physics program}; and the Event Plane Detector (EPD) improves the trigger and the event-plane resolution \reftag[Adams:2019fpo]{EPD}.

In the fixed-target configuration, a gold target is placed at $z=2.01$~m from the center of the detector.
Compared with the collider mode, it extends the reach to lower center-of-mass energies and provides a larger rapidity coverage on the target side.
The first dedicated fixed-target physics run was Au+Au at $\sqrt{s_{NN}}=3$~GeV in 2018.

\begin{figure}[t]
\centering
\includegraphics[width=\linewidth]{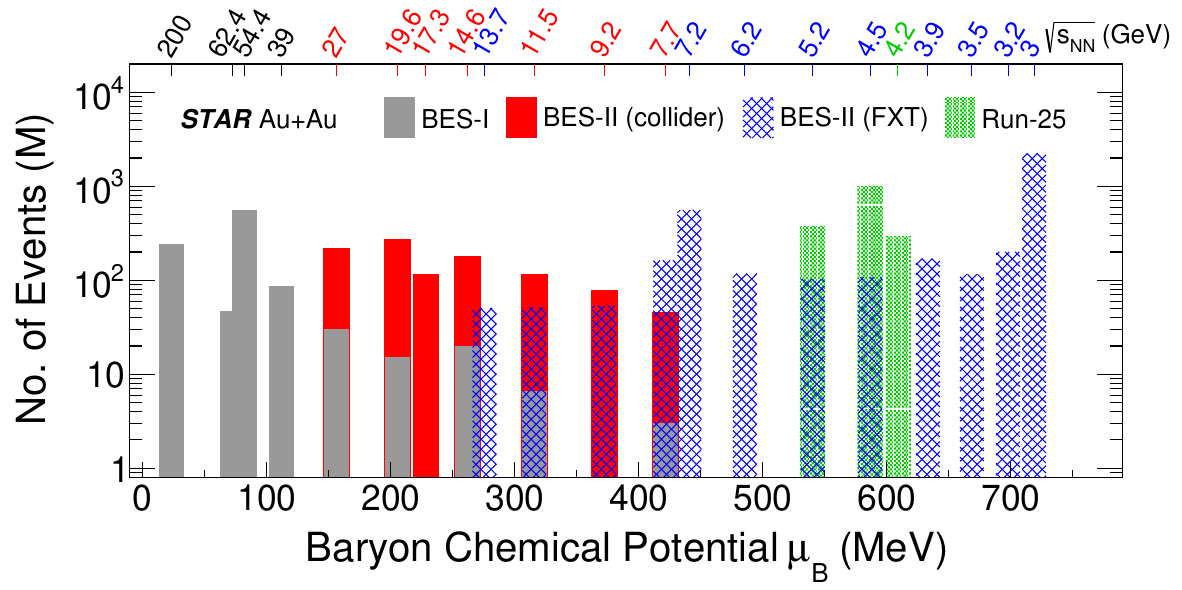}
\caption{
Number of recorded Au+Au events as a function of the collision energy and of the corresponding $\mu_B$,
for the different running periods and configurations.
}
\label{fig:statistics}
\end{figure}

\Cref{fig:statistics} summarizes the statistics of the recorded Au+Au collision samples for the different running periods and configurations,
as a function of the collision energy and of the corresponding baryon chemical potential.
The sample sizes span about three orders of magnitude,
and the Run-21 3~GeV dataset, the largest fixed-target sample, has about 2 billion events.

Throughout these proceedings, unless stated otherwise, for the STAR results vertical bars show statistical uncertainties, and shaded rectangles or boxes show systematic ones.

\section{(Net-)proton number fluctuations}
\label{sec:netp}

\subsection{Observables and Notations}

The moments and cumulants are used to quantify the shape of the event-by-event multiplicity distribution
\reftag[Zhang:2026dny]{review of cumulant measurements}.
Let $N$ denote the event-by-event multiplicity of a given conserved charge,
and $\delta N=N-\langle N\rangle$ its deviation from the event average.
The central moments of the distribution are $\mu_n=\langle(\delta N)^n\rangle$,
while the cumulants $C_n$ are given by combinations of these moments.
The lowest four orders are:
\begin{align}
C_1 &= \langle N\rangle, \qquad
C_2 = \langle(\delta N)^2\rangle, \qquad
C_3 = \langle(\delta N)^3\rangle, \nonumber\\
C_4 &= \langle(\delta N)^4\rangle - 3\langle(\delta N)^2\rangle^2 .
\label{eq:cumulants}
\end{align}

The cumulants of a conserved charge $q=B,Q,S$ are related to the susceptibilities of the QCD partition function,
\begin{equation}
\chi_n^q=\frac{1}{VT^3}\,C_n^q ,
\label{eq:chi}
\end{equation}
where $V$ is the volume and $T$ the temperature of the system.
The temperature and the volume are not directly accessible in experiment,
so ratios of cumulants of the same charge are usually taken, which cancels $V$ and $T$,
so that these ratios can be compared directly with the corresponding ratios of susceptibilities from lattice QCD calculations
\reftag[Gavai:2010zn]{lattice susceptibilities},
and with model predictions, such as $C_4/C_2 = \chi_4/\chi_2$.

An alternative set of observables, more natural for the discussion of genuine multi-particle correlations,
is provided by the factorial cumulants $FC_n$,
which can be written as linear combinations of the ordinary cumulants:
\begin{align}
FC_1 &= C_1, \qquad
FC_2 = -C_1 + C_2, \qquad
FC_3 = 2C_1 - 3C_2 + C_3, \nonumber\\
FC_4 &= -6C_1 + 11C_2 - 6C_3 + C_4 .
\label{eq:factorial}
\end{align}
Compared with ordinary cumulants, factorial cumulants remove trivial fluctuation terms and extract genuine multi-particle correlations.

Earlier STAR publications denote the factorial cumulants by $\kappa_n$,
while different conventions are also used by some theorists and other experimentalists.
To avoid confusion, the ordinary cumulants are written as $C_n$ and the factorial cumulants as $FC_n$ throughout these proceedings.

\subsection{Energy dependence of the (net-)proton $C_4/C_2$}

Higher-order cumulants of conserved charges are among the most established fluctuation observables in the BES program
\reftagstar[STAR:2020tga]{BES-I net-proton cumulants}.
Experimentally, the net-proton number is used as a proxy for the net-baryon number,
and the cumulants of the net-proton number distribution are measured.

\begin{figure}[t]
\centering
\includegraphics[width=0.45\linewidth]{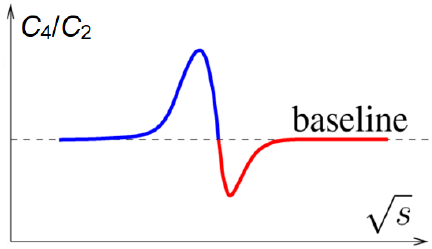}
\caption{
A non-monotonic trend of $C_4/C_2$ of the net-proton number distribution as a function of the collision energy is expected to signal the critical end point.
\reftag[Stephanov:2011pb]{Stephanov critical fluctuations}.
}
\label{fig:c4c2theory}
\end{figure}

As illustrated in \Cref{fig:c4c2theory},
theory predicts a non-monotonic energy dependence for the fourth-order cumulant ratio $C_4/C_2$,
with the structure expected for a freeze-out trajectory passing in the vicinity of the critical point.

\begin{figure}[t]
\centering
\includegraphics[width=\linewidth]{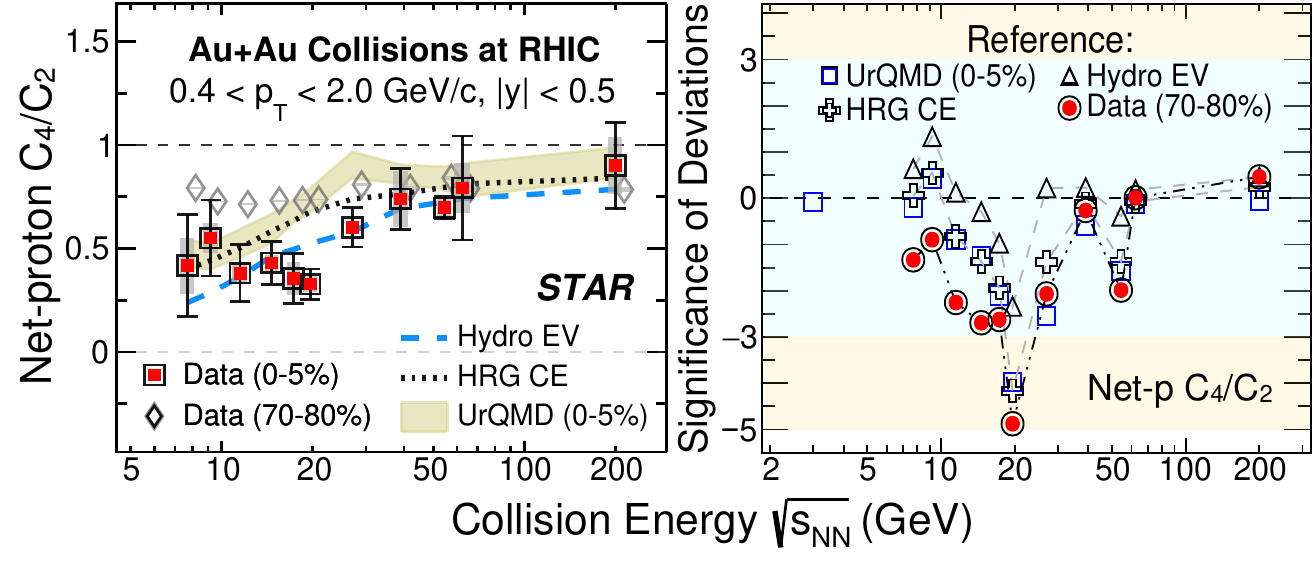}
\caption{
Left: the $C_4/C_2$ of the net-proton number distribution in 0--5\% central Au+Au collisions as a function of the collision energy,
compared with non-critical references.
Right: the significance of the deviation from them
\reftag[STAR:2025zdq]{STAR BES-II net-proton cumulants}.
}
\label{fig:netpcol}
\end{figure}

The high precision STAR measurements in the collider mode are shown in \Cref{fig:netpcol}.
The left panel presents the $C_4/C_2$ of the net-proton number distribution in the 0--5\% most central Au+Au collisions,
measured over $\sqrt{s_{NN}}=7.7$--$27$~GeV with BES-II data, together with the results from BES-I up to $200$~GeV
\reftagstar[STAR:2025zdq]{BES-II net-proton cumulants PRL 2025}.
Four non-critical references are compared with the data:
the UrQMD transport model \reftagthry[Bass:1998ca,Bleicher:1999xi]{UrQMD},
a hadron-resonance-gas calculation in the canonical ensemble \reftagthry[Braun-Munzinger:2020jbk]{hadron-resonance-gas, canonical ensemble},
a hydrodynamic calculation with excluded volume \reftagthry[Vovchenko:2021kxx]{hydrodynamics with excluded volume},
and the STAR measurements from peripheral (70--80\%) collisions.

The right panel shows the energy dependence of the significance of the deviation from the non-critical baseline,
which is evaluated as
\begin{equation}
\mathrm{significance} =
\frac{\mathrm{Data}-\mathrm{Reference}}{\sigma_{\mathrm{total}}} ,
\label{eq:significance}
\end{equation}
where the reference is taken from the non-critical baselines mentioned above.
A deviation of about $2$--$5\sigma$ is observed at $\sqrt{s_{NN}}=19.6$~GeV.
The minimum seen in the data is a characteristic feature of the proposed critical-point signature.
This may imply that the freeze-out trajectory approaches the critical region,
and measurements at higher baryon density are therefore anticipated.

\begin{figure}[t]
\centering
\includegraphics[width=\linewidth]{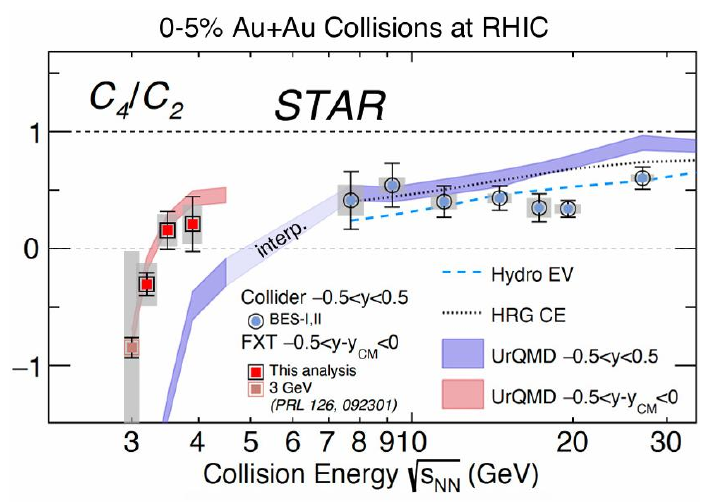}
\caption{
The $C_4/C_2$ of the proton number distribution in 0--5\% central Au+Au collisions,
updated with fixed-target results at $\sqrt{s_{NN}}=3.2$, 3.5 and 3.9~GeV,
compared with non-critical references
\reftag[Sweger:QM2025]{STAR FXT proton cumulants QM 2025}.
}
\label{fig:profxt}
\end{figure}

The $C_4/C_2$ measurement is extended to the fixed-target energies $\sqrt{s_{NN}}=3.2$, 3.5 and 3.9~GeV
\reftagprel[Sweger:QM2025]{STAR FXT proton high-order cumulants QM 2025},
as shown in \Cref{fig:profxt}, where it is compared with the previously published $3$~GeV result
\reftagstar[STAR:2021fge,PhysRevC.107.024908]{STAR 3 GeV net-proton cumulants}
and with the non-critical references.
These are the first measurements of proton number fluctuations at these energies.
Since the antiproton yield is very small, the cumulants of the proton number are used instead of those of the net-proton number.
In mid-central to peripheral collisions and for lower-order cumulants, the systematic uncertainty of $C_4/C_2$ is substantially reduced with respect to the published $3$~GeV result,
and the most central $C_4/C_2$ is consistent with the non-critical baseline from the UrQMD model \reftagthry[Bass:1998ca,Bleicher:1999xi]{UrQMD}.
Volume fluctuations remain a major challenge in the high-baryon-density region.
A new fitting approach has been proposed to suppress volume fluctuations
\reftag[Wang:2025fve]{new fitting approach PLB 2025}.
Before it is applied to the STAR data, the approach is being tested with the UrQMD model \reftagprel[Wang:CPOD2026]{STAR new fitting approach in UrQMD, CPOD 2026}
and with the JAM model \reftag[Xu:2026qvi]{new fitting approach applied in JAM},
which indicates that the initial volume fluctuations are largely suppressed.

\subsection{Hyper-order factorial cumulants}

The hyper-order factorial cumulants have been proposed as useful observables for studying first-order phase transitions
\reftag[Bzdak:2018uhv]{two-component model for first-order phase transition}.
They are expected to grow in magnitude with order,
and a sign-alternating pattern is predicted near a first-order phase transition or in the presence of a two-component structure,
so that the presence, or absence, of these features serves as a diagnostic of the QCD phase transition.

\begin{figure}[t]
\centering
\includegraphics[width=\linewidth]{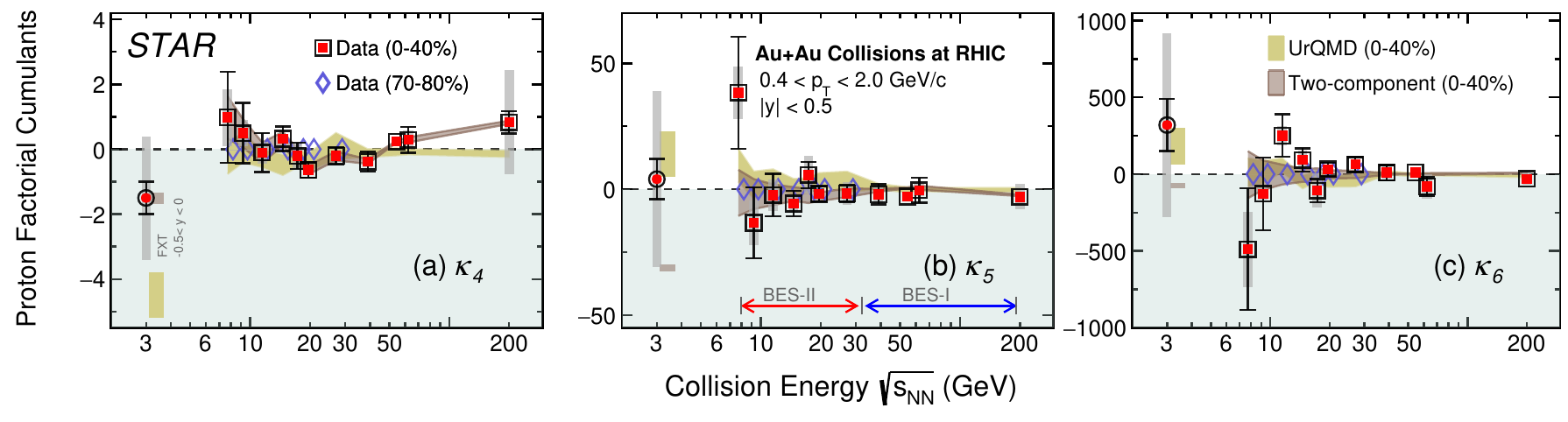}
\caption{
Energy dependence of the proton factorial cumulants in Au+Au collisions,
compared with the UrQMD model expectation and the two-component model.
The symbol $\kappa_n$ in the figure denotes $FC_n$
\reftag[STAR:2025ydk]{STAR hyper-order proton factorial cumulants}.
}
\label{fig:hyperorder}
\end{figure}

The most recent STAR analysis reports the fourth-, fifth- and sixth-order factorial cumulants of the proton number distribution in Au+Au collisions
\reftagstar[STAR:2025ydk]{STAR hyper-order proton factorial cumulants}.
The results for the 0--40\% and 70--80\% centrality classes are shown in \Cref{fig:hyperorder}.
The proton $FC_4$ to $FC_6$ fluctuate around zero, in agreement with the UrQMD model \reftagthry[Bass:1998ca,Bleicher:1999xi]{UrQMD},
and no sign change is observed within the uncertainties in the central collisions.
No evidence for a two-component structure associated with a first-order phase transition is therefore found in the present data.

\subsection{Rapidity scan of the (factorial) cumulants}
\label{sec:rapidity}

The correlation length diverges at the critical point, and remains large in its vicinity.
Freeze-out smearing maps this coordinate-space correlation length onto an extended rapidity range.
A rapidity scan can therefore probe the long-range correlations near the critical point
\reftag[Ling:2015yau]{rapidity independence of reduced factorial cumulants}.
When the measured rapidity window is small compared with the range of the correlations, $\Delta y \ll \Delta y_{\mathrm{corr}}$,
the $n$-th order factorial cumulants scale as $(\Delta y)^n$, so that the reduced factorial cumulants $FC_n/FC_1^{\,n}$ are expected to be independent of the window width
\reftag[Ling:2015yau]{rapidity dependence of factorial cumulants}.

\begin{figure}[t]
\centering
\includegraphics[width=\linewidth]{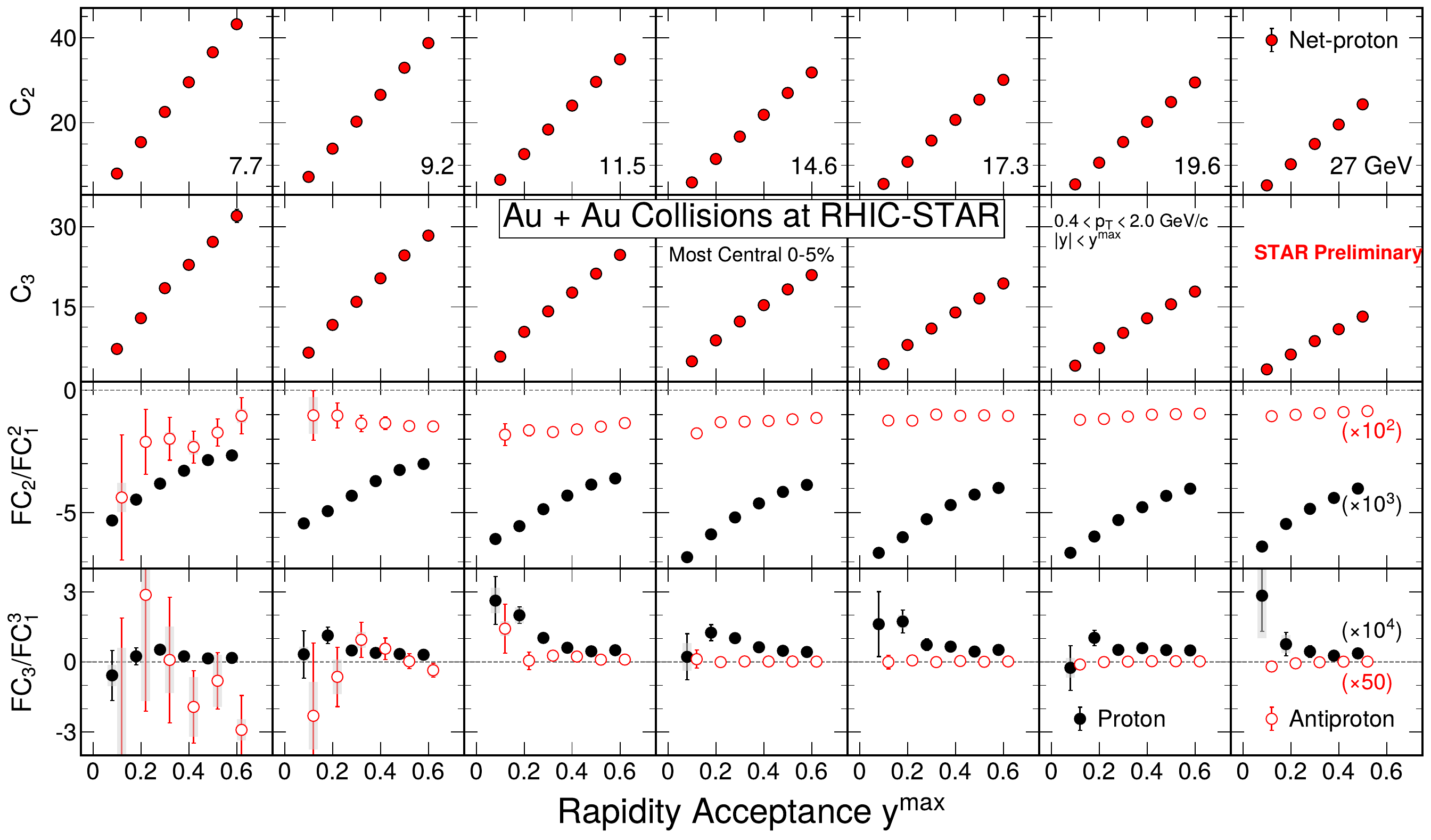}
\caption{
Rapidity-window dependence of the net-proton $C_2$ and $C_3$ and of the reduced factorial cumulants $FC_2/FC_1^{\,2}$ and $FC_3/FC_1^{\,3}$
of the proton and antiproton number distributions in Au+Au collisions at $\sqrt{s_{NN}}=7.7$--$27$~GeV
\reftag[Huang:CPOD2026]{STAR net-proton rapidity scan}.
}
\label{fig:rapidity}
\end{figure}

A precision measurement of the reduced factorial cumulants of the proton and antiproton number distributions
has been performed in Au+Au collisions at $\sqrt{s_{NN}}=7.7$--$27$~GeV as a function of the rapidity window
\reftagprel[Huang:CPOD2026]{STAR net-proton rapidity scan}.
The proton $FC_2/FC_1^{\,2}$ ratio does not follow this rapidity independence,
and the observed dependence on the window is consistent with the trend predicted by hydrodynamic calculations
that incorporate the short-range repulsion
\reftag[Bzdak:2025rhp]{hydrodynamic calculations with short-range repulsion}.
For the proton $FC_3/FC_1^{\,3}$ ratio and for the corresponding antiproton ratios, on the other hand,
the approximate rapidity independence is found to hold within the uncertainties.
The cumulants $C_2$ and $C_3$ of the net-proton distribution were also measured as a function of the rapidity window,
and they increase monotonically with the window width and with decreasing collision energy.
These results are used in the finite-size scaling analysis presented in \cref{sec:fss},
where the susceptibilities are constructed from the measured cumulants.
The rapidity-window dependence of the cumulants and of the reduced factorial cumulants is summarized in \Cref{fig:rapidity}.

\subsection{Finite-size scaling}
\label{sec:fss}

A finite-size scaling (FSS) method has been proposed to extract the critical $\mu_B$ from the rapidity-window dependence of the net-proton cumulants
\reftag[Sorensen:2024mry]{A. Sorensen, P. Sorensen, arXiv:2405.10278}.
Applied to the published BES-I measurements of the net-proton cumulants
\reftag[STAR:2020tga]{BES-I net-proton cumulants},
the method gives a critical chemical potential of $\mu_{Bc}\sim635$~MeV.

In this method, a susceptibility is constructed from the measured cumulants as
\begin{equation}
\chi_n=\frac{C_n(W,\mu_{\mathrm{fo}})}{T_{\mathrm{fo}}^3\,W\,\mathrm{d}V_{\mathrm{fo}}/\mathrm{d}y} ,
\label{eq:fsschi}
\end{equation}
where $C_n(W,\mu_{\mathrm{fo}})$ is the $n$-th order net-proton cumulant measured in a rapidity window of width $W=\Delta y$,
$T_{\mathrm{fo}}$ and $\mathrm{d}V_{\mathrm{fo}}/\mathrm{d}y$ are the freeze-out temperature and the freeze-out volume per unit rapidity,
taken from thermal-model fits to the measured particle yields
\reftag[Andronic:2017pug]{chemical freeze-out parameterization},
and $W\,\mathrm{d}V_{\mathrm{fo}}/\mathrm{d}y$ represents the sub-volume of the system that corresponds to the rapidity window.
The susceptibility is expected to follow the scaling form
\begin{equation}
\chi(L,t)=L^{\gamma/\nu}\,\Phi\!\left(t\,L^{1/\nu}\right) ,
\label{eq:scaling}
\end{equation}
where $L$ is the characteristic size of the system, here represented by the rapidity window,
$t$ denotes the distance to the critical point, and $\Phi$ is a universal function.
The critical exponents $\gamma=1.237$ and $\nu=0.630$ are those of the three-dimensional Ising universality class
\reftag[sengers2009experimental]{three-dimensional Ising critical exponents}.
Plotting $\chi L^{-\gamma/\nu}$ as a function of $tL^{1/\nu}$ should then bring the data points from different rapidity windows and collision energies onto a single power-law curve,
and the location of the critical point is obtained by varying the assumed value of $\mu_{Bc}$ in $t$ ($t=(\mu_{Bc}-\mu_{B})/\mu_{Bc}$) until the scaling is satisfied.

\begin{figure}[t]
\centering
\includegraphics[width=\linewidth]{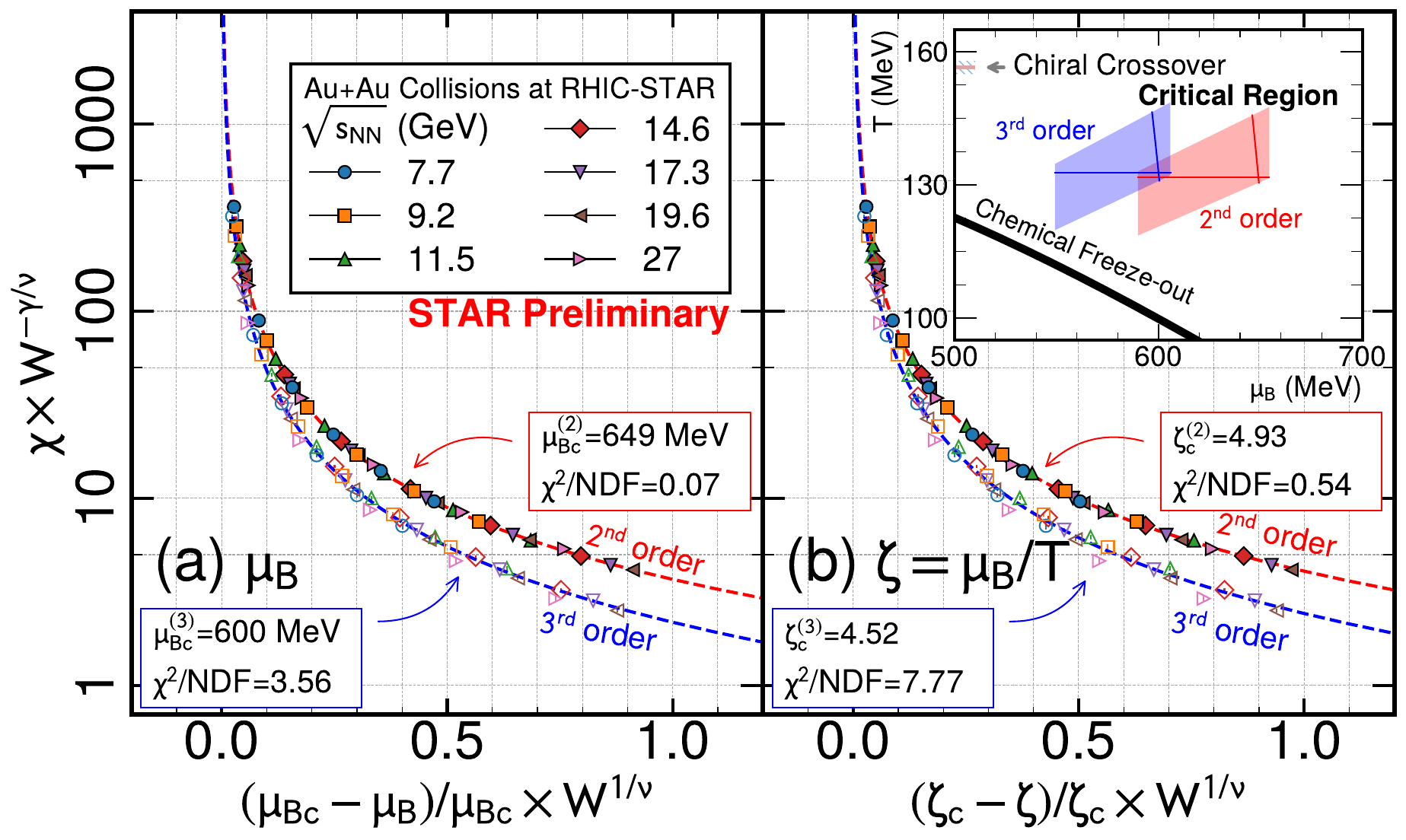}
\caption{
Finite-size scaling of the second- and third-order susceptibilities for $\mu_{Bc}$ (left) and $\zeta_c$ (right).
The inset shows the resulting critical region in the $(\mu_B,T)$ plane
\reftag[Huang:CPOD2026]{STAR finite-size scaling of net-proton cumulants}.
The error bars show the statistical and systematic uncertainties, added in quadrature.
}
\label{fig:fssregion}
\end{figure}

In this analysis, both $\mu_{Bc}$ and $\zeta_c$, with $\zeta\equiv\mu_B/T$, are extracted.
The resulting candidate region is shown in the inset panel of \Cref{fig:fssregion},
and the BES-II results give $(\mu_B,T)\sim(600,130)$~MeV with the uncertainties accounted for
\reftagprel[Huang:CPOD2026]{STAR finite-size scaling of net-proton cumulants}.
The candidate region is in agreement with the critical point suggested by recent models \reftagthry[Fu:2023lcm,Gao:2016qkh,Gao:2020fbl,Gunkel:2021oya]{model predictions of the critical point}.

\begin{figure}[t]
\centering
\includegraphics[width=\linewidth]{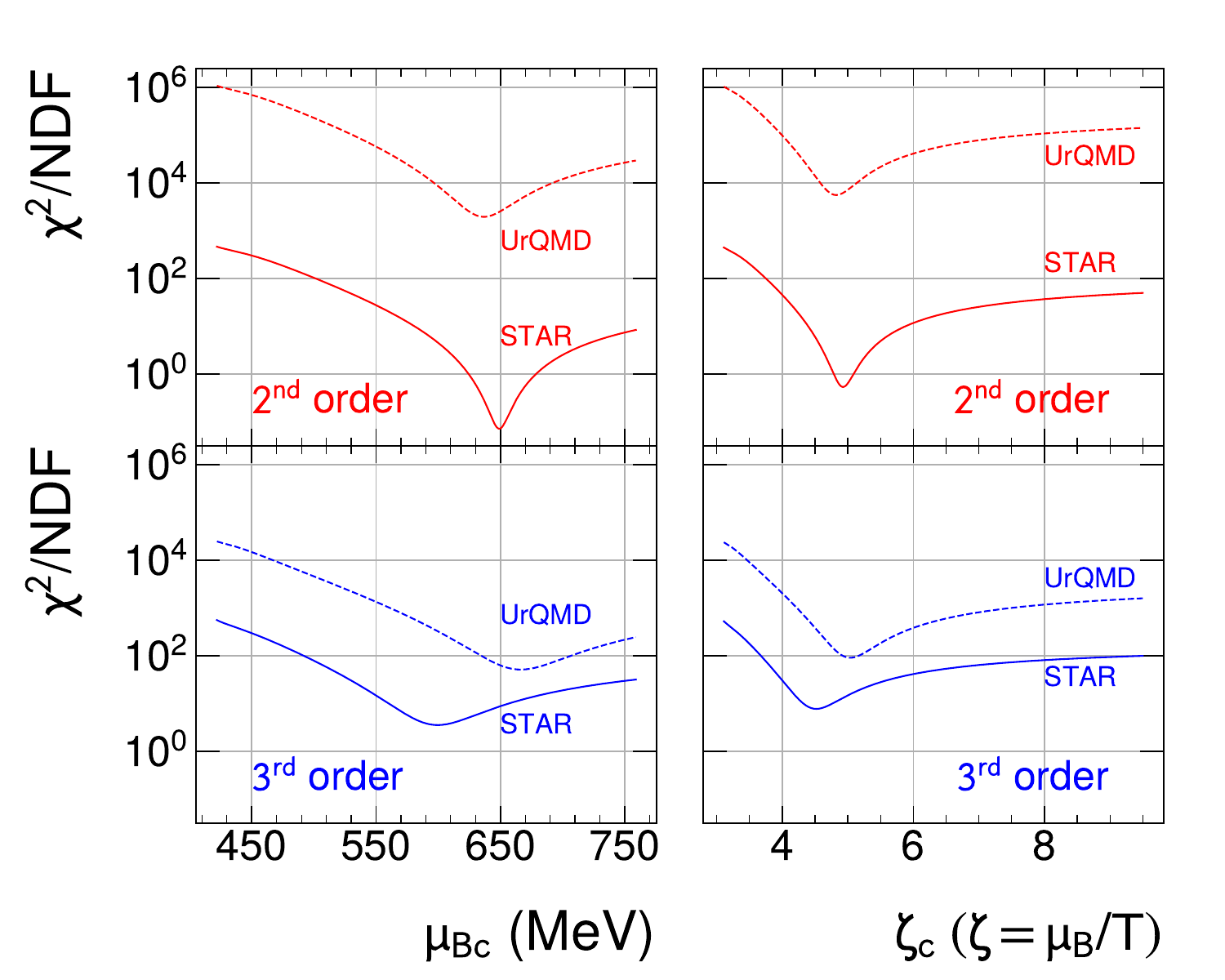}
\caption{
$\chi^2/\mathrm{NDF}$ of the power-law fit as a function of the assumed $\mu_{Bc}$ and $\zeta_c$,
for the STAR data (solid) and for the UrQMD model (dashed)
\reftag[Huang:CPOD2026]{STAR finite-size scaling of net-proton cumulants}.
}
\label{fig:fsschi2}
\end{figure}

The fit quality is shown in \Cref{fig:fsschi2}, where $\chi^2/\mathrm{NDF}$ is presented as a function of the assumed $\mu_{Bc}$ and of $\zeta_c$, for the STAR data and for the UrQMD model.
The power-law fit to the UrQMD model data returns a much larger $\chi^2/\mathrm{NDF}$,
indicating no statistical evidence for the critical scaling in the transport model.

\section{Relative particle yield fluctuations}
\label{sec:nudyn}

The fluctuation of particle yield ratios is an observable with two features that are important for the present discussion.
The dynamical fluctuation measure of a pair of particle species $A$ and $B$ is defined as
\begin{equation}
\nu_{\mathrm{dyn}}[A,B] =
\frac{\langle N_A(N_A-1)\rangle}{\langle N_A\rangle^2}
+\frac{\langle N_B(N_B-1)\rangle}{\langle N_B\rangle^2}
-2\,\frac{\langle N_A N_B\rangle}{\langle N_A\rangle\langle N_B\rangle},
\label{eq:nudyn}
\end{equation}
where $N_A$ and $N_B$ are the event-by-event multiplicities of the two species
\reftag[Pruneau:2002yf]{nu\_dyn definition PRC 2002}.
It measures the relative strength of fluctuations with respect to correlations.
The measure is expected to be insensitive to the detector efficiency,
and it is robust against initial volume fluctuations,
which makes it especially well suited to low collision energies,
where the volume fluctuation background is most severe.

\begin{figure}[t]
\centering
\includegraphics[width=\linewidth]{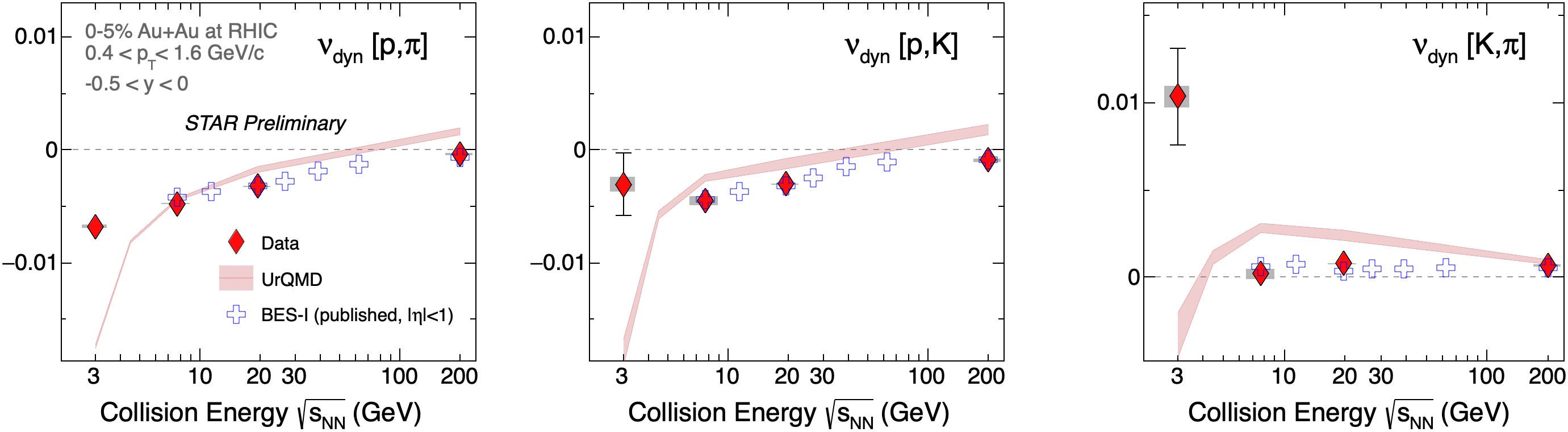}
\caption{
Energy dependence of relative particle yield fluctuations in Au+Au collisions,
compared with BES-I published results and the UrQMD model expectation
\reftag[Pandav:CPOD2026]{STAR nu\_dyn measurements BES-II}.
}
\label{fig:nudyn}
\end{figure}

Measurements of $\nu_{\mathrm{dyn}}[p,\pi]$, $\nu_{\mathrm{dyn}}[p,K]$ and $\nu_{\mathrm{dyn}}[K,\pi]$
have been performed at $\sqrt{s_{NN}}=3$, 7.7, 19.6 and 200~GeV
\reftagprel[Pandav:CPOD2026]{STAR nu\_dyn measurements BES-II}.
Both $\nu_{\mathrm{dyn}}[p,\pi]$ and $\nu_{\mathrm{dyn}}[p,K]$ show a monotonic dependence on the collision energy,
and the trends are qualitatively reproduced by the hadronic transport model UrQMD \reftagthry[Bass:1998ca,Bleicher:1999xi]{UrQMD}.
At $\sqrt{s_{NN}}=3$~GeV the data show an enhancement of $\nu_{\mathrm{dyn}}[K,\pi]$,
with the opposite trend in the model, as shown in \Cref{fig:nudyn}.

\section{Mean transverse momentum correlations}
\label{sec:meanpt}

Transverse momentum correlations are an inclusive observable
that is sensitive to several physics sources:
conserved-charge fluctuations,
temperature and energy-density fluctuations,
and initial-state correlations
\reftag[Gavin:2003cb,Kovalenko:2015+H,Schenke:2020uqq,Liu:2025fbu]{pT correlator theory reviews}.
The observable is the mean transverse momentum correlator
\begin{equation}
C_{p_T} =
\frac{\sqrt{\langle \Delta p_{T,i}\,\Delta p_{T,j}\rangle}}
{\langle\langle p_T\rangle\rangle},
\qquad i\neq j ,
\label{eq:cpt}
\end{equation}
where $\Delta p_{T,i}=p_{T,i}-\langle\langle p_T\rangle\rangle$ is the deviation of the transverse momentum of particle $i$ from the event-average mean transverse momentum,
and the average in the numerator is taken over all pairs of particles within an event and over all events.
Being inclusive, the correlator does not require particle identification,
and it is robust against initial volume fluctuations and against the details of the centrality selection.

\begin{figure}[t]
\centering
\includegraphics[width=\linewidth]{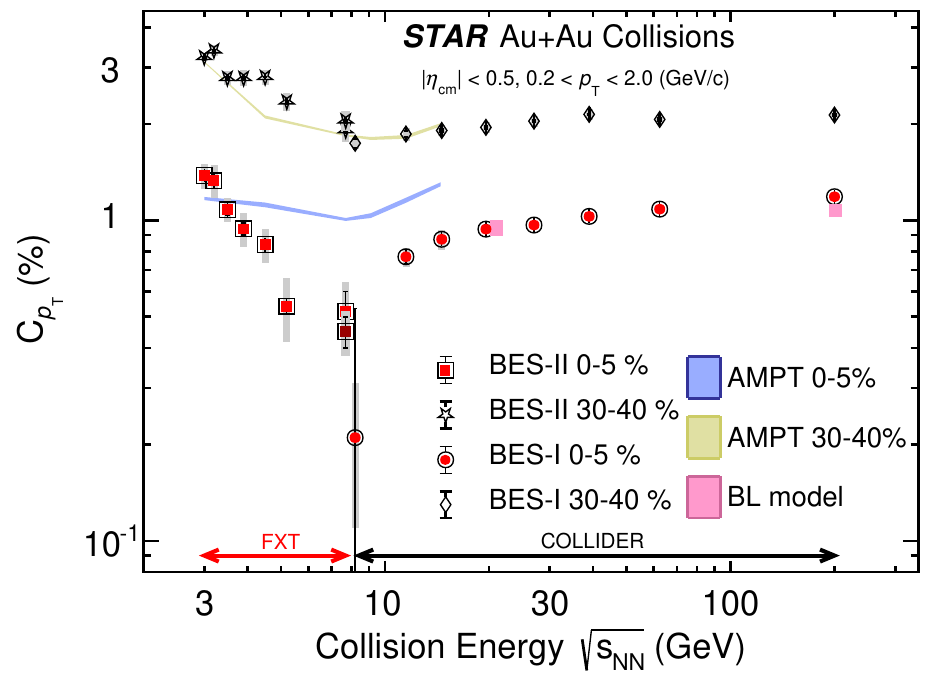}
\caption{
Collision energy dependence of the mean transverse momentum correlator $C_{p_T}$,
compared with BES-I measurements and with the AMPT model
\reftag[Manikandhan:2026hxm]{STAR mean pT correlations}.
}
\label{fig:meanpt}
\end{figure}

As shown in \Cref{fig:meanpt}, a clear non-monotonic energy dependence is observed in the most central collisions,
with the dip located in the high-baryon-density region ($\sqrt{s_{NN}}=5.2$--$7.7$~GeV)
\reftagstar[Manikandhan:2026hxm]{STAR mean pT correlations}.
The correlator has been measured in Au+Au collisions at RHIC.
In the 0--5\% most central events the significance of the non-monotonicity is about $5\sigma$,
while the same procedure applied to the AMPT model \reftagthry[Zhang:2025yyd]{AMPT} yields only $1.4\sigma$.
It is worth noting that a critical enhancement of the correlation, rather than a depletion,
would be expected if critical phenomena contributed significantly in this energy range,
and the mechanism responsible for the observed dip therefore requires further investigation.

\section{Baryon--strangeness correlations}
\label{sec:cbs}

Correlations between conserved charges are sensitive to the degrees of freedom that are relevant in the medium,
because the susceptibilities of the conserved charges are directly determined by the charge content of the relevant degrees of freedom.
A particularly useful combination is the baryon--strangeness correlation
\begin{equation}
C_{BS} = -3\,\frac{\langle BS\rangle_c}{\langle S^2\rangle_c},
\qquad
\langle XY\rangle_c = \langle XY\rangle - \langle X\rangle\langle Y\rangle ,
\label{eq:cbs}
\end{equation}
where $B$ and $S$ denote the net-baryon and net-strangeness numbers
\reftag[Koch:2005vg]{Koch baryon strangeness correlation}.
In a quark--gluon plasma, strangeness is carried by strange quarks with $B_s=-S_s/3$,
so that $C_{BS}\approx 1$,
whereas in a hadron gas $C_{BS}$ deviates from this value because $B$ and $S$ are carried by different hadrons.
The ratio $C_{BS}$ is therefore a probe of the change in the effective degrees of freedom across the transition.

\begin{figure}[t]
\centering
\includegraphics[width=\linewidth]{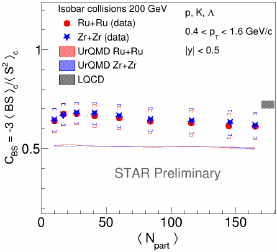}
\caption{
Baryon--strangeness correlation $C_{BS}$ as a function of $\langle N_{\mathrm{part}}\rangle$ in Ru+Ru and Zr+Zr collisions at $\sqrt{s_{NN}}=200$~GeV,
compared with the UrQMD model and lattice QCD
\reftag[LI2026100505]{STAR isobar conserved charge correlations}.
}
\label{fig:cbs}
\end{figure}

The measurement has been performed in Ru+Ru and Zr+Zr collisions at $\sqrt{s_{NN}}=200$~GeV
\reftagprel[LI2026100505]{STAR isobar conserved charge correlations SQM 2026},
which provide two systems with the same mass number but different proton numbers (44 for Ru and 40 for Zr).
The correlation is constructed from the proton, kaon and $\Lambda$ multiplicities.
The measured $C_{BS}$ is higher than the UrQMD model prediction \reftagthry[Bass:1998ca,Bleicher:1999xi]{UrQMD},
and consistent, within the uncertainties, with the lattice QCD calculation \reftag[Bollweg:2024epj]{lattice QCD CBS},
as shown in \Cref{fig:cbs}.
The results of the two systems are consistent within the uncertainties,
and no clear system dependence is observed between Zr+Zr and Ru+Ru.

\section{Speed of sound}
\label{sec:cs2}

The squared speed of sound characterizes the local stiffness of the equation of state of strongly interacting matter,
\begin{equation}
c_s^2 = \left.\frac{\partial P}{\partial\epsilon}\right|_{s/n_B}
      = \left.\frac{\mathrm{d}\ln T}{\mathrm{d}\ln s}\right|_{s/n_B} ,
\label{eq:cs2}
\end{equation}
and lattice QCD calculations predict a minimum of $c_s^2$ in the crossover region followed by an increase with temperature
\reftag[HotQCD:2014kol,Borsanyi:2013bia]{speed of sound lattice QCD}.

The extraction uses the logarithmic derivative approach
in ultra-central collisions, where the impact-parameter fluctuations are minimized,
so that $c_s^2$ is given by the logarithmic response of the mean transverse momentum
to the charged-particle multiplicity,
\begin{equation} c_s^2 \approx \frac{\mathrm{d}\ln\langle p_T\rangle}
{\mathrm{d}\ln\langle \mathrm{d}N_{\mathrm{ch}}/\mathrm{d}\eta\rangle} .
\label{eq:cs2log} \end{equation}
The charged-particle spectra are extrapolated to $p_T=0$,
and the ultra-central event classes are defined by the charged-particle multiplicity
measured above a transverse momentum threshold of $p_T>225$~MeV/$c$,
chosen so as to minimize the residual sensitivity of the extraction to the centrality estimator.

\begin{figure}[t]
\centering
\includegraphics[width=\linewidth]{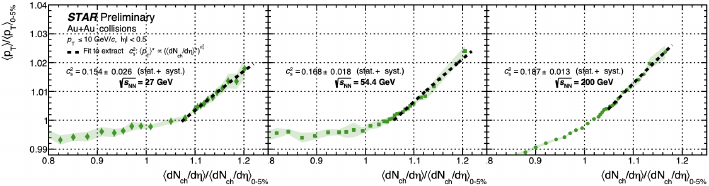}
\caption{
Normalized $\langle p_\mathrm{T}\rangle$ as a function of normalized charged-particle multiplicity in ultra-central Au+Au collisions at $\sqrt{s_{NN}}=27$, 54.4 and 200~GeV,
with the power-law fits used to extract $c_s^2$
\reftag[BROODO2026100514]{STAR speed of sound from mean pT}.
}
\label{fig:cs2fit}
\end{figure}

\begin{figure}[t]
\centering
\includegraphics[width=\linewidth]{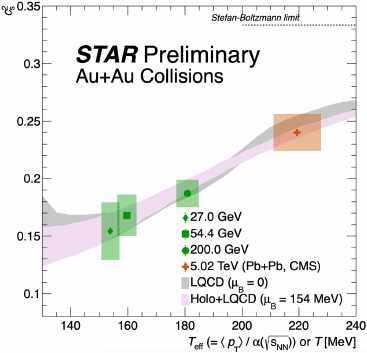}
\caption{
$c_s^2$ proxies as a function of inferred temperature $T_\mathrm{eff}$ extracted from Au+Au collisions at RHIC,
compared with CMS and lattice QCD
\reftag[BROODO2026100514]{STAR speed of sound from mean pT}.
}
\label{fig:cs2}
\end{figure}

\Cref{fig:cs2fit} shows the mean transverse momentum of charged particles as a function of the charged-particle multiplicity
in ultra-central Au+Au collisions at $\sqrt{s_{NN}}=27$, 54.4 and 200~GeV,
together with the power-law fits used to extract $c_s^2$
\reftagprel[BROODO2026100514]{STAR speed of sound from mean pT}.
The extracted $c_s^2$ values are $0.154\pm0.026$, $0.168\pm0.018$ and $0.187\pm0.013$
for $\sqrt{s_{NN}}=27$, 54.4 and 200~GeV, respectively.
This corresponds to effective temperatures in the range $T_{\mathrm{eff}}\approx155$--$180$~MeV
through the empirical mapping $T_{\mathrm{eff}}=\langle p_T\rangle/\alpha(\sqrt{s_{NN}})$,
where the coefficient $\alpha$ is determined from published hydrodynamic calculations \reftag[Gardim:2024zvi]{mean pT to Teff mapping},
which rely on a lattice QCD equation of state, and is extrapolated to the RHIC energies.
The values are compared with lattice QCD calculations as a function of $T_{\mathrm{eff}}$ in \Cref{fig:cs2},
and they are in good agreement.
This is the first controlled extraction of the temperature dependence of $c_s^2$ at RHIC energies.

\section{Summary and outlook}
\label{sec:summary}

In these proceedings, recent fluctuation measurements from STAR are reported.
Several results show hints of non-trivial physics in the high-baryon-density region, such as
the energy dependence of the net-proton number $C_4/C_2$,
the rapidity scan of proton number fluctuations,
and the mean transverse momentum correlation measurements.
At $\sqrt{s_{NN}}=3$~GeV the relative particle yield fluctuations deviate notably from the UrQMD model,
which otherwise describes them qualitatively at the higher energies;
the baryon--strangeness correlation and the extraction of the speed of sound are consistent with lattice QCD.

More theoretical work is needed in order to understand the underlying physics in these measurements.
In addition, data analysis with more data from the last run is under way.

\section*{Acknowledgments}

The studies with the STAR experiment were supported by the U.S. Department of Energy Office of Science.

\bibliographystyle{unsrt-abbrv}
\bibliography{reference}

\end{document}